# Abrupt Shifts in Loudness Highlight Key Changes, and Motivic Sequences Sustain Predictability Under Tonal Ambiguity

*Chen-Gia Tsai*

Independent Researcher (cgtsai1971@gmail.com)

## Abstract

Predictive accounts of music cognition have largely focused on how recipients respond to surprise and uncertainty, leaving comparatively unexplored how signal producers organize information to shape predictive processing. Applying a generalized Bayesian observer to 898 movements of Western tonal music, I examined how composers coordinated dynamics and melody with two geometric features of inferred tonal states: displacement between adjacent posterior distributions over 24 candidate keys and their summed concentration, a measure of tonal clarity. Dynamic discontinuities (abrupt shifts in notated loudness) preferentially coincided with peaks in tonal-state displacement. Both increases and decreases in loudness became more likely at larger displacement peaks and were more frequent at key changes identified by expert annotators. In melody, motivic sequences (melodic patterns restated at successive pitch levels) preferentially occurred under tonal ambiguity. Across diverse observer settings and in analyses with movement fixed effects, joint models consistently linked dynamic discontinuities primarily to high displacement and motivic sequences primarily to low posterior concentration. These findings suggest two principles of cross-dimensional signal organization: dynamic discontinuity to mobilize attention in preparation for evidence of a new key, and melodic regularity to recruit short-term memory and sustain predictability without resolving tonal ambiguity. Together, these results illustrate how corpus analysis can shed light on the possible cognitive functions of compositional choices.

**Keywords:** tonal cognition | latent-state inference | event segmentation | melodic expectation | computational musicology

## Significance Statement

How do signal producers guide recipients’ predictions when underlying structures change or become ambiguous? Music offers a test case because composers coordinate several dimensions of sound while listeners infer an underlying key. Analysis of Western tonal music from the Baroque era to the early twentieth century reveals two principles. Abrupt shifts in loudness highlight key changes, potentially preparing listeners for evidence of a new key. Melodic patterns repeated at successive pitch levels are especially common under tonal ambiguity and may allow listeners to sustain predictability through short-term memory. Analogous principles may underlie pitch register shifts at topic transitions in speech and parallelism amid semantic ambiguity in poetic language.

# Introduction

Human-generated signals are organized in ways that shape how recipients process them. In Western tonal music, listeners infer an underlying key (tonal state) from unfolding musical events to predict and organize pitches (Temperley, 2007). Listeners can sense when the key changes (Tsai et al., 2026) and how clearly it is established (Toiviainen and Krumhansl, 2003; Tsai et al., 2026). Musical scores document how composers coordinate harmony, melody, rhythm, and dynamics (loudness), offering a means of investigating the cognitive functions of signal organization. Predictive accounts of music cognition have focused primarily on the receiving end, examining how listeners respond to surprise and uncertainty (Pearce, 2018; Gold et al., 2019; Vuust et al., 2022; Mas-Herrero and Marco-Pallarés, 2025). Although tonality is central to music perception (Mehr, 2025), models of pitch expectation have focused primarily on the prediction of individual events (Pearce, 2018; Di Liberto et al., 2020; Kern et al., 2022), with less emphasis on tonality as an evolving latent state. At the signal-generating end, a question has rarely been investigated quantitatively in large musical corpora: how do composers organize other musical dimensions when the latent tonal state changes or becomes ambiguous?

Two distinct cognitive challenges arise in tonal music: a change of key may require listeners to revise their tonal beliefs, whereas weak or conflicting evidence may leave the key ambiguous. I propose two principles of cross-dimensional signal organization: dynamic discontinuities to highlight key changes, and motivic sequences (successive restatements of a melodic motif at different pitch levels) to sustain predictability under tonal ambiguity.

The first principle draws on the role of perceptual discontinuities in event segmentation and the updating of internal representations (McAdams et al., 2022; Zacks et al., 2007; Burunat et al., 2024). A sudden change in dynamics may orient attention before evidence of a new key has been fully integrated, consistent with accounts of proactive attentional allocation (Baldwin and Kosie, 2021). I therefore hypothesize that dynamic discontinuities preferentially occur at key changes.

The second principle concerns how predictability can be sustained under tonal ambiguity. Melodic contour provides an important cue for recognizing transposed melodies in short-term memory (Dowling and Fujitani, 1971), and previous research has linked motivic repetition to increased predictability and perceived thematic coherence (Temperley, 2019; Hall and Pearce, 2021, 2025). When successive statements of a motif imply different keys, upcoming melodic events may thus become more predictable even as certainty about the underlying tonal state decreases. This interplay of regularity and ambiguity has a counterpart in poetic language, where parallelism foregrounds the form of the message and ambiguity is intrinsic to the poetic function (Jakobson, 1960, pp. 356, 368–371). This parallel suggests a broader principle of artistic signal organization: regularity in surface form can sustain predictability while leaving another level of representation ambiguous. I therefore hypothesize that motivic sequences preferentially occur in tonally ambiguous passages.

Here, I test these hypotheses in 24 subcorpora of the Distant Listening Corpus (Hentschel et al., 2025), which spans the Baroque to the early twentieth century and includes expert harmonic and key annotations. A generalized Bayesian observer represents the tonal state of each passage as a posterior distribution over the 24 major and minor keys. I compare two geometric features of adjacent posterior distributions. Displacement ($D^2$) measures the change in tonal state between successive windows and typically peaks at key changes. Summed concentration ($S_\Sigma$) reflects tonal clarity across the two windows (Tsai, 2026). Specifically, I examine whether dynamic discontinuities are associated primarily with displacement and motivic sequences primarily with low concentration. For dynamics, the analysis distinguishes the association with the magnitude of displacement from a preference for its local maxima beyond that magnitude. The first hypothesis is also tested against expert annotations of key changes, which do not depend on the observer.

# Results

## Tonal-state geometry in two musical passages

Two passages illustrate how composers coordinate dynamics and melody with distinct features of tonal-state geometry (Fig. 1), computed using sliding pairs of adjacent four-bar windows at the reference observer setting specified in advance (Tsai, 2026). In the slow movement of Beethoven’s Piano Sonata Op. 2 No. 2, a *fortissimo* at m. 58 coincides with the arrival of D minor after a D-major passage and with a local maximum of $D^2$ (Fig. 1*A*). In Chopin’s Mazurka Op. 30 No. 2, a one-bar motif is stated five times, each statement a step higher than the last (Fig. 1*B*). Individual statements provide weak to moderate evidence for a key, and the most probable key shifts across the passage. Posterior support is therefore spread across several candidates, yielding a low $S_\Sigma$ (0.37, compared with a median of 0.53 across all spans).

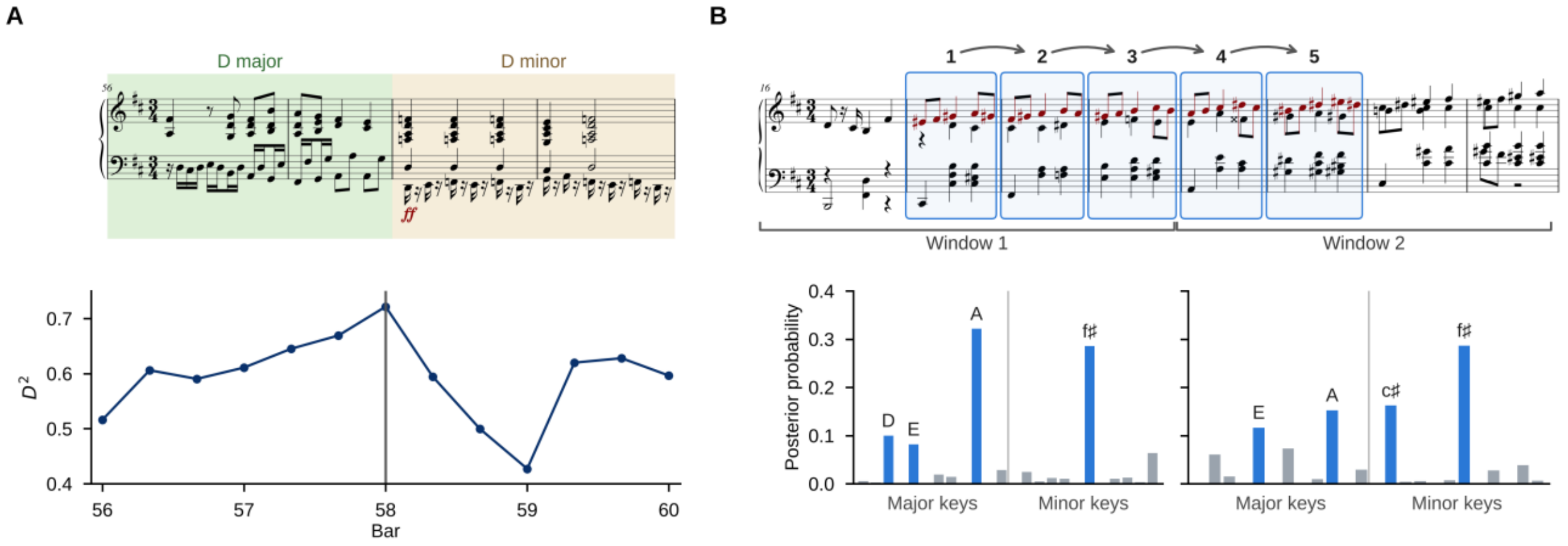

**Fig. 1.** Two distinct configurations of tonal-state geometry. (*A*) Beethoven, Piano Sonata Op. 2 No. 2, second movement, mm. 56–59. The *fortissimo* at m. 58 coincides with a local maximum of $D^2$ (four-bar windows) at the transition from D major to D minor. (*B*) Chopin, Mazurka Op. 30 No. 2, mm. 16–23. Boxes mark five successive statements of a one-bar motif, and red notes indicate the melodic line of the sequence. The five statements establish melodic regularity despite tonal ambiguity. Columns show posterior probabilities over the 12 major and 12 minor keys for the two four-bar windows, with the four most probable keys in each window highlighted in blue.

## Dynamic discontinuities and tonal-state displacement

Across the 581 movements with explicit dynamic markings, 9,176 dynamic discontinuities were identified (*SI Appendix*). Dynamic discontinuities occurred at 6.1% of local maxima of $D^2$, compared with 4.8% at metrically matched non-peak positions within the same movement (rate ratio = 1.29, 95% CI 1.23–1.35). This preference for local maxima persisted after accounting for the magnitude of $D^2$ (odds ratio, OR, for the local-maximum indicator = 1.28, 95% CI 1.21–1.36). Among these maxima, both increases and decreases in loudness became more likely with increasing $D^2$ (OR per SD of $D^2$ = 1.20, 95% CI 1.14–1.26, and 1.19, 1.13–1.26, respectively, Fig. 2*A*). Mean $D^2$ peaked at the onset of both types of marking (Fig. 2*B*). In a joint model including both geometric features, $D^2$ remained positively associated with dynamic discontinuities (OR per SD = 1.18, 95% CI 1.14–1.21), whereas $S_\Sigma$ showed little association (OR per SD = 1.05, 0.99–1.10). With two-bar windows, the preference for $D^2$ maxima also held. At this scale, the association with $D^2$ was stronger for increases than for decreases, whereas this difference was not significant with four-bar windows (*SI Appendix*, Tables S1 and S2).

Dynamic discontinuities also marked notated section boundaries, occurring more frequently at section starts than elsewhere (OR = 3.47, 95% CI 2.91–4.14, *SI Appendix*). Section starts accounted for only 0.5% of grid points but contained 15% of remote key changes. Their mean $D^2$ was also higher than that of other positions (0.26 vs. 0.16, *SI Appendix*).

## Annotated key changes

Relative to positions without an annotated key change (147,955 grid points in 577 movements), dynamic discontinuities were more likely at key changes between closely related keys (744 changes, OR = 3.0, 95% CI 2.4–3.7) and between distantly related keys (1,044 changes, OR = 4.0, 3.3–4.9). This held for increases and decreases alike (*SI Appendix*, Table S3). As raw rates, dynamic discontinuities occurred at 24.1% of the remote key changes and at 4.0% of the positions without a key change. In a model that also included both geometric features, $D^2$ remained associated with dynamic discontinuities (OR per SD = 1.16, 95% CI 1.12–1.21), whereas $S_\Sigma$ did not. Both types of key change also remained associated. The categorical annotations and the continuous displacement thus each carried information about where dynamic discontinuities occur (*SI Appendix*).

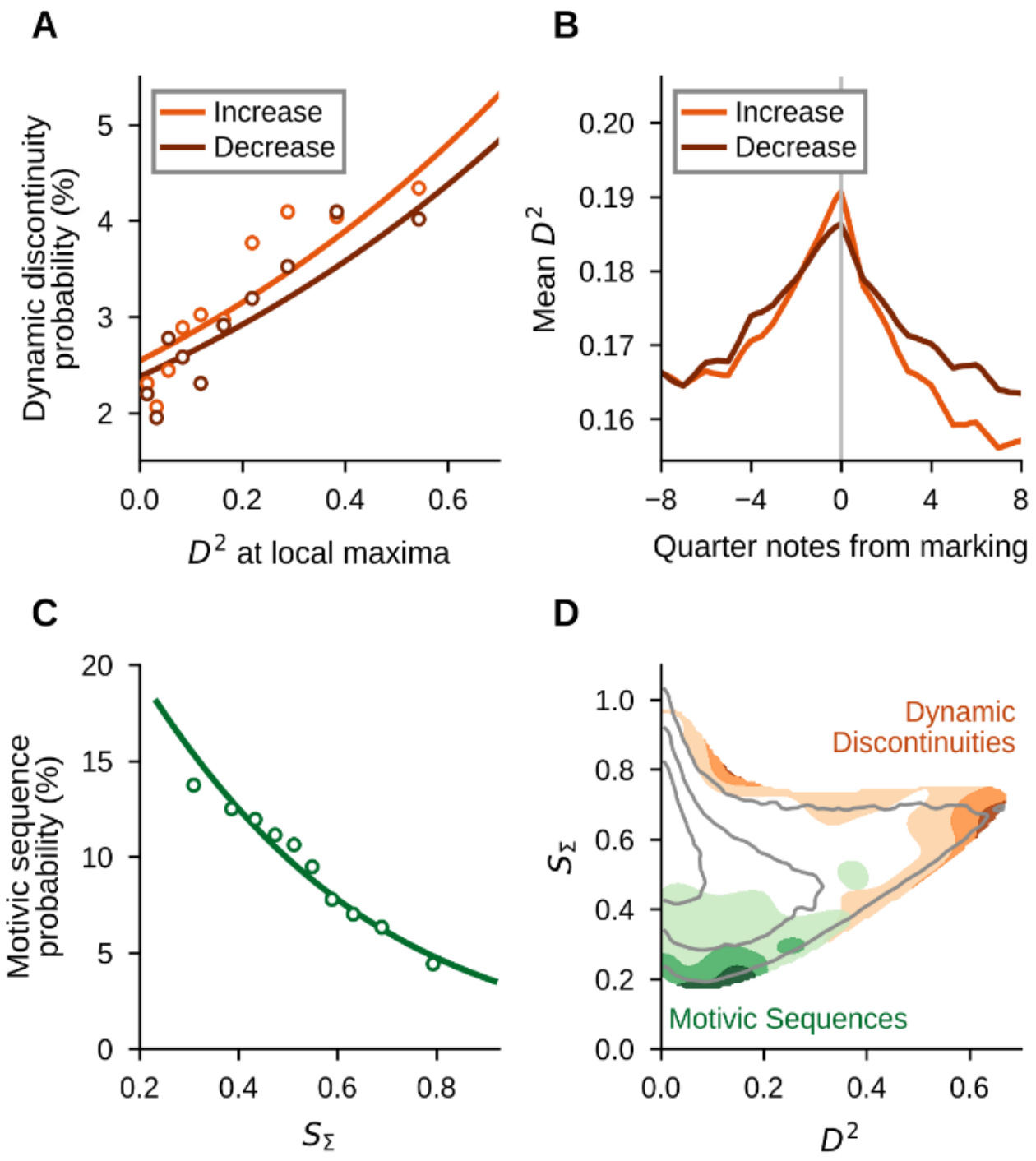

**Fig. 2.** Dynamic discontinuities and motivic sequences follow distinct features of tonal-state geometry. (*A*) Probability of sudden dynamic increases and decreases at local maxima of $D^2$ (four-bar windows). Lines show predicted probabilities from logistic models with covariates, and open circles show observed proportions in deciles of $D^2$. (*B*) Mean $D^2$ around sudden dynamic increases and decreases, aligned to the onset of the marking. (*C*) Probability that an eight-bar span contains the middle bar of a motivic sequence passage, as a function of $S_\Sigma$. The line shows predicted probabilities from a logistic model, and open circles show observed proportions in deciles of $S_\Sigma$. (*D*) Regions of the $D^2$–$S_\Sigma$ plane where dynamic discontinuities (orange) and motivic sequences (green) are enriched relative to all grid points or all spans. Shading from light to dark marks density ratios of at least 1.25, 1.5 and 1.75. Gray contours show the distribution of all analyzed pairs of adjacent four-bar windows, pooling the grid points of the dynamics analysis and the spans of the sequence analysis with equal weight. From outer to inner, they enclose regions where this density exceeds 5%, 20% and 50% of its maximum.

## Motivic sequences and tonal ambiguity

Across 897 movements, 8,027 of 84,343 valid eight-bar spans contained the middle bar of one of 1,095 motivic sequence passages. In a logistic model including both features, motivic sequence occurrence decreased with $S_\Sigma$ (OR per SD = 0.67, 95% CI 0.62–0.73, Fig. 2*C*), whereas its association with $D^2$ was nonsignificant (OR = 1.04, 0.98–1.11).

### Distinct regions of tonal-state geometry

Dynamic discontinuities were enriched in regions of large $D^2$, whereas motivic sequences were predominantly enriched in regions of low $S_\Sigma$ (Fig. 2*D*). Neither device was enriched in the region of highest background density, enclosed by the innermost gray contour, where both occurred less often than overall (*SI Appendix*).

### Robustness

Both joint models were refitted at 528 settings of $\alpha$ and $k$, the parameters governing the effective evidence strength of the observer. At every setting, dynamic discontinuities remained positively associated with $D^2$ and motivic sequences negatively associated with $S\Sigma$, while the other predictor in each model showed only weak associations (*SI Appendix*). The same pattern emerged in within-movement analyses: with movement fixed effects, the OR per SD was 1.18 (95% CI 1.15–1.21) for $D^2$ in the dynamics model and 0.65 (0.59–0.71) for $S\Sigma$ in the sequence model. The corresponding ORs for the other predictor were 1.00 and 1.09, respectively (*SI Appendix*, Table S4).

## Discussion

Predictive accounts of music cognition have advanced our understanding of how listeners form expectations and respond to surprise and uncertainty (Pearce, 2018; Di Liberto et al., 2020; Kern et al., 2022; Mas-Herrero and Marco-Pallarés, 2025). Yet how composers organize music around changes and ambiguity of the underlying key has rarely been examined. Here, a generalized Bayesian observer applied to more than two centuries of Western tonal music separated how far the tonal state moves from how clearly it is established. Dynamic discontinuities and motivic sequences were associated primarily with tonal-state displacement and with uncertainty, respectively. These findings suggest two principles of cross-dimensional signal organization: abrupt shifts in loudness to prepare listeners for key changes, and melodic regularity to sustain predictability under tonal ambiguity.

The alignment of dynamic discontinuities with peaks in tonal-state displacement suggests that composers coordinate dynamics with the cognitive demands of tonal-state updating. During remote key changes, an initial decrease followed by an increase in intraparietal sulcus activity suggests that listeners disengage from the previous tonal model and re-engage attentional control to integrate evidence for a new key (Tsai et al., 2026). Because $D^2$ incorporates tonal evidence from both before and after a dynamic discontinuity, the peak in mean $D^2$ at the onset of these markings is consistent with a proactive function: abrupt shifts in loudness may mobilize attention while evidence for the new key is still accumulating (Baldwin and Kosie, 2021). In predictive-coding terms, such attentional orienting may increase the precision assigned to relevant prediction errors, thereby facilitating the updating of the tonal model (Koelsch et al., 2019). The greater prevalence of dynamic discontinuities and remote key changes, together with larger mean $D^2$ at notated section starts, suggests that dynamics and tonality jointly reinforce event segmentation at formal boundaries (Zacks et al., 2007). A comparable form of cross-dimensional signal organization occurs in speech, where changes in pitch register mark topic transitions (Riou, 2017).

Both abrupt increases and decreases in loudness became more likely with increasing $D^2$, suggesting that their shared property of discontinuity is central to this function. The stronger association for increases with two-bar windows (*SI Appendix*, Table S1) may reflect the role of rising sound intensity as an elementary warning cue that enhances orienting responses and phasic alertness (Bach et al., 2008).

The preferential occurrence of motivic sequences at low $S_{\Sigma}$ suggests that composers exploit melodic regularity to sustain event-level predictability when certainty about the underlying tonal state is low. The weak to moderate evidence for different keys across successive statements of the motif in the Chopin passage (Fig. 1*B*) illustrates how sequences can destabilize tonal contexts and facilitate key changes (Caplin, 1998). Previous research has linked motivic repetition to increased predictability and perceived thematic coherence (Temperley, 2019; Hall and Pearce, 2021, 2025). Short-term memory of the recurring melodic and rhythmic pattern may thus enable listeners to anticipate subsequent statements even in the absence of a clearly established key (Dowling and Fujitani, 1971; Narmour, 2000; Tsai, 2024). This interpretation echoes the music-theoretical observation that in tonally unstable sequences, attention may shift toward the recurring pattern while the sense of key remains suspended until a cadence re-establishes it (Sprick, 2018).

In artistic expression, the persistence of ambiguity can itself be part of the aesthetic experience. In poetic language, for example, parallelism foregrounds linguistic patterning amid semantic ambiguity (Jakobson, 1960, pp. 368–371). The present corpus findings lend quantitative support to a comparable principle of signal organization in music: regularity at one level of representation can sustain predictability despite ambiguity at another.

Fig. 2*D* reveals a feature shared by the two compositional devices: both are underrepresented in the region of highest background density but enriched in distinct, less typical regions of tonal-state geometry. This distribution suggests a form of cross-dimensional markedness that may reflect the demands of large-scale musical organization, particularly the articulation of sectional transitions and the temporary suspension of tonal clarity (Caplin, 1998; Tsai, 2024). The cognitive functions of these devices may thus extend beyond local predictive processing, contributing to the shaping of affective and motivational arcs over the course of a movement (Krumhansl, 1996; Lehne and Koelsch, 2015).

This study has several limitations. The analyses of key changes rely on expert annotations of local keys (Hentschel et al., 2025), which reflect analytical judgments. Motivic sequences with units longer than two bars were not considered. The use of dynamic markings changed considerably over the period covered by the 24 subcorpora, which are not necessarily representative of this repertoire. Large orchestral works, in particular, are underrepresented.

By relating dynamics and melody to the geometry of inferred tonal states across nearly 900 movements, this study illustrates how signal producers coordinate different musical dimensions to shape predictive processing. The approach can be extended to other dimensions, such as texture, register and instrumentation (Tsai, 2024). Perceptual and neuroimaging studies could test whether dynamic discontinuities mobilize attention at key changes and thereby facilitate belief updating. They could also test whether motivic sequences recruit melodic short-term memory under tonal ambiguity and thereby enhance perceived coherence. Both devices may also increase liking (Gold et al., 2019; Mas-Herrero and Marco-Pallarés, 2025).

# Materials and Methods

## Corpus

The study used version 3.2 of the Distant Listening Corpus (DLC) (Hentschel et al., 2025), which provides note tables, harmonic annotations, dynamic markings and bar information for each movement. The harmonic annotations, including local keys and chord labels, were made by trained annotators following the DCML annotation standard (Hentschel et al., 2021, 2025). The analyses included the 24 subcorpora that were retained in previous work after screening the applicability of the key profiles (Tsai, 2026) and that contain movements with explicit dynamic markings. They span works from Corelli to Rachmaninoff and Medtner (*SI Appendix*, Table S5). A movement was eligible if it had note, bar and harmonic annotation tables. The analysis of dynamics included the eligible movements with at least one explicit dynamic marking. The analysis of motivic sequences included those with at least one valid eight-bar span (see *Motivic sequences*).

## Bayesian tonal observer

Let $\mathbf{x}$ denote the normalized, duration-weighted pitch-class distribution of a window and $\mathbf{f}_i$ the Temperley–Kostka–Payne profile of candidate key $i$ (Temperley, 2007). Following the generalized Bayesian framework (Bissiri et al., 2016), the posterior over the 24 major and minor keys under a uniform reference prior is

$$P(i \mid \mathbf{x}) = \frac{\exp[-N\, D_{KL}(\mathbf{x} \parallel \mathbf{f}_i)]}{\sum_{j=1}^{24} \exp\left[-N\, D_{KL}\left(\mathbf{x} \parallel \mathbf{f}_j\right)\right]},$$

where $N = k(h_{\mathrm{b}}B)^{\alpha}$ is the effective evidence strength (Tsai, 2026). The harmonic density $h_{\mathrm{b}}$ is the number of DCML chord labels in a movement divided by its number of notated bars, $B$ is the window length in bars, and $(\alpha, k) = (0.30, 3.4)$ is the reference setting of that work. A window was valid if it contained at least half a quarter note of sounding notes. For a preceding window with posterior $\mathbf{p}$ and a following window with posterior $\mathbf{q}$, tonal-state displacement was $D^2 = \|\mathbf{q} - \mathbf{p}\|^2$ and posterior concentration was $S_{\Sigma} = \|\mathbf{p}\|^2 + \|\mathbf{q}\|^2$.

## Dynamic discontinuities

Dynamics were analyzed with four-bar windows, the scale shared by all analyses, and with two-bar windows to capture more local tonal transitions. $D^2$ and $S_{\Sigma}$ were computed on a time grid consisting of every bar start and each integer number of quarter notes after it within the bar. For a grid point $t$, the preceding window was $[t - L, t)$ and the following window $[t, t + L)$, with $L$ equal to $B$ times the nominal bar length at $t$. Grid points whose windows extended beyond the movement, crossed a discontinuity of the notated timeline or were invalid were excluded.

Level markings (*ppp* to *fff*) were taken from the DCML chord tables. A change in the prevailing dynamic level was classified as sudden unless an increase was preceded by a notated crescendo, or a decrease by a decrescendo, within the two preceding nominal bars. A local maximum of $D^2$ exceeded both neighboring valid grid points (for plateaus, see *SI Appendix*). The rate of sudden changes at local maxima was compared with the mean rate at non-peak grid points of the same movement at the same offset from the bar start, with 95% intervals from 1,000 movement-level bootstrap resamples.

Each grid point was assigned the events whose onsets fell before the next grid point. Logistic models included indicators for the start of a notated section (a double bar line, final bar line or repeat sign) and the downbeat, together with subcorpus fixed effects. Models of any sudden change additionally included either standardized $D^2$ and $S_{\Sigma}$ (the joint model) or standardized $D^2$ and a local-maximum indicator. $D^2$ and $S_{\Sigma}$ were standardized over all grid points with a known prevailing dynamic level. Separate binomial logistic models of sudden increases and decreases with standardized $D^2$ and the covariates were fitted to the eligible local maxima of $D^2$. Predicted probabilities were averaged over their observed covariates at each value of $D^2$. Because adjacent grid points share most of their windows, standard errors were cluster-robust with movements as clusters (*SI Appendix*).

## Motivic sequences

Pitch-class distributions were accumulated bar by bar, and windows of $B = 4$ bars were aligned with bar lines. An eight-bar span consisted of two adjacent four-bar windows, the first yielding $\mathbf{p}$ and the second $\mathbf{q}$, and spans were formed starting at every bar of a movement. A span was valid if both of its windows were valid and its bars were continuous.

Motivic sequence detection followed earlier computational approaches to identifying successive transposed patterns (Giraud et al., 2012, 2015), adapted here to a single melodic line drawn from the note tables without reference to analytical annotations. The melodic line consisted of the highest note attacked at each onset, provided that no higher note attacked earlier was still sounding, and notes continued by a tie were not treated as new attacks. Melodic units of one or two bars were compared between successive statements. Two statements were related by transposition if their onset positions relative to the start of each unit overlapped by at least 80% of their union, with at least four common onsets. In addition, the median pitch difference at common onsets had to be nonzero, not a multiple of an octave and smaller than an octave in absolute value, and at least 75% of the pitch differences had to lie within one semitone of that median. Each statement had to contain at least three distinct pitch classes. A sequence required at least three successive statements whose transposition intervals differed by no more than one semitone from the first, so that both real and tonal sequences were included. Overlapping sequences were merged into passages.

A span was counted as containing a sequence passage if it contained the middle bar of the passage. A logistic regression modeled whether a span contained a sequence passage, with standardized $S_\Sigma$ and $D^2$ and subcorpus fixed effects. Because spans formed at every bar overlap by up to seven bars, standard errors were clustered by movement. Predicted probabilities were averaged over the observed covariates of all spans at each value of $S_\Sigma$.

## Enrichment in the $D^2$–$S_\Sigma$ plane

The enrichment of grid points with a sudden dynamic change and of spans containing a sequence passage in the plane of $D^2$ and $S_\Sigma$ was the ratio of their Gaussian kernel density to that of all grid points or all spans (*SI Appendix*).

## Key changes

Annotated local-key states were defined by absolute tonic and mode. A key change was an onset on the dynamics grid ($B = 4$) at which the annotated state changed, with the previous local key holding throughout the preceding window and the new local key throughout the following window. Under the operational classification adopted here, changes from a major key to the major key on its dominant or subdominant, or to its relative minor, and from a minor key to its relative major, were near, and all other changes were remote. Positions without a key change were grid points with no annotated change within the two windows and with a known local key at the start of the preceding window. Both were restricted to valid grid points of the dynamics analysis. Separate logistic models of any sudden change, increases and decreases included indicators for near and remote key changes, together with the covariates, fixed effects and clustering of the dynamics analysis. A further model of any sudden change added $D^2$ and $S_\Sigma$, standardized as in the dynamics analysis.

### Sensitivity analyses

To assess robustness to the evidence strength of the observer, both joint models were refitted at 528 settings ($\alpha$ from 0 to 1 in steps of 0.1 and $k$ from 0.6 to 10 in steps of 0.2). Events, spans, covariates and samples were held fixed, and $D^2$ and $S_\Sigma$ were restandardized at each setting. Both joint models were also refitted with movement fixed effects in place of subcorpus fixed effects, after excluding movements without variation in the outcome. Neither analysis was part of the hypothesis family.

### Multiple comparisons

The 21 hypothesis tests listed in *SI Appendix*, Table S6, were treated as one family, with $P$ values adjusted using the Holm procedure. The $P$ value of the rate ratio was derived from its bootstrap interval under a normal approximation on the log scale, and the remaining $P$ values were obtained from movement-clustered Wald tests. Reported 95% CIs are unadjusted. The section-start odds ratio and the odds ratios of annotated key changes in the model including $D^2$ and $S_\Sigma$ were not part of the hypothesis family.

### Software and data

Analyses used Python 3.13 with NumPy, pandas, SciPy and statsmodels. Score excerpts were engraved with music21 and Verovio from the DLC note tables. The DLC is available at https://dcmlab.github.io/distant_listening_corpus/.

# Supporting Information Appendix

Abrupt shifts in loudness highlight key changes, and motivic sequences sustain predictability under tonal ambiguity

## Supporting Information Text

### Dynamic discontinuities

Pitch-class durations were integrated exactly from note onsets and durations, so that notes crossing a window boundary contributed only their sounding portion within each window. Grid points were excluded where the notated timeline was discontinuous within the two windows, for example at repeat jumps or alternative endings.

Level markings at the same onset formed one event. An event was a sudden increase if its highest level exceeded the prevailing dynamic level and a sudden decrease if its lowest level was below it, and the last marking at the onset defined the new prevailing dynamic level. Increases preceded by a notated crescendo, and decreases preceded by a decrescendo or diminuendo, within the two preceding nominal bars were not classified as sudden. Accents such as *sf* and *fp* were not treated as level changes, and markings with an unknown preceding level were excluded.

A run of equal $D^2$ values that exceeded the valid grid points on either side was treated as a plateau, and every grid point on it counted as a local maximum. Points at movement ends or next to invalid points were not considered as local maxima. The comparison rate for a peak was the mean rate of the non-peak grid points in the same movement at the same offset from the bar start, and the rate ratio was the number of peaks carrying a sudden change divided by the sum of these comparison rates. Peaks without an eligible matched non-peak position were excluded from the rate-ratio analysis ($B = 4$: 24 of 37,074 local maxima). The 95% intervals came from 1,000 bootstrap resamples of movements (random seed 20261215, restarted for each comparison).

For Fig. 2*B*, $D^2$ time series were aligned to the onset of each sudden dynamic change and averaged separately for increases and decreases from eight quarter notes before to eight quarter notes after the marking. Eligible events were sudden changes whose onset lay within a run of valid grid points and for which at least one metrically matched position was available ($B = 4$: 8,630 of 9,176 events, comprising 4,300 increases and 4,332 decreases, with two events counted as both). $D^2$ was sampled at intervals of 0.25 quarter notes relative to the onset by linear interpolation between adjacent valid grid points. Values whose neighboring grid points were not both valid were treated as missing, which left at least 4,161 increases and 4,202 decreases at every offset.

The 9,176 sudden dynamic changes occurred in 536 of the 581 movements with explicit dynamic markings. Three fell at grid points with an unknown prevailing dynamic level and 516 at grid points whose four-bar windows were invalid, which left 8,657 events at the grid points of the four-bar regressions. Because more than one event can fall before the next grid point, these events occupied 8,564 grid points in 531 movements, and 82 of these grid points carried both an increase and a decrease. The Fig. 2*B* sample (8,630 events) is defined by its own eligibility rule and is therefore not identical to this set.

The start of a section was defined by a double bar line, final bar line or repeat sign. Increases and decreases were compared with a multinomial logit model (no event, increase, decrease), from which subcorpora without an increase or without a decrease were excluded. Grid points at which the prevailing dynamic level was unknown were excluded from all regressions, which left 204,073 grid points in 579 of the 581 movements with four-bar windows. In all dynamics models, $D^2$ and $S_\Sigma$ were standardized over these grid points, including the models fitted to local maxima and the models of key changes. The 577 movements of the key-change analysis are those among the 579 with at least one position without a key change or a key change that met the window conditions.

## Section starts

Among the grid points in the four-bar dynamics analysis, section starts accounted for 0.5% (995 of 204,073). Dynamic discontinuities occurred at 25.0% of section starts and at 4.1% of other grid points, mean $D^2$ was 0.26 at section starts and 0.16 elsewhere, and 15% of the 1,044 remote key changes fell on section starts.

## Annotated key changes and the largest displacements

For the grid points with the highest $D^2$ (top 1%), the distance to the nearest annotated change of local key was measured in nominal bars. Among these 2,041 grid points, 55% lay within one nominal bar of an annotated change of local key (any change of annotated tonic or mode, not only the key changes of the key-change models), and dynamic discontinuities occurred at 8.2% of all 2,041 of these positions, irrespective of their distance to a key change. Dynamic discontinuities were concentrated on downbeats overall (64.5% of the 8,564 event-containing grid points, compared with 32.6% of all 204,073 grid points). Among the highest-displacement positions, 32.8% fell on downbeats, and dynamic discontinuities occurred at 17.0% of these 670 downbeats and at 3.9% of the 1,371 other positions. These rates are descriptive.

## Joint distribution of dynamic discontinuities and sequences

For Fig. 2*D*, $D^2$ and $S_\Sigma$ of adjacent four-bar windows at $(\alpha, k) = (0.30, 3.4)$ were taken for all grid points of the dynamics analysis with a known prevailing dynamic level (204,073 grid points, 8,564 with a sudden dynamic change) and for all valid eight-bar spans of the sequence analysis (84,343 spans, 8,027 containing the middle bar of a sequence passage). Densities were estimated in the untransformed plane by Gaussian kernel density estimation (scipy.stats.gaussian_kde), with a bandwidth factor of 0.25. The density of the event positions and that of the reference population (all eligible grid points, or all eligible spans) were estimated separately and each integrated to 1, so that a ratio of 1 corresponds to the same relative density as in the reference population. Each reference density was estimated from a random subsample of 40,000 observations drawn without replacement (random seed 20261214), and each event density from all event-containing observations. Shading marks ratios of at least 1.25, 1.5 and 1.75.

A combined density of all four-bar window pairs was estimated in the same way from 40,000 grid points and 40,000 spans, so that the two analyses carried equal weight. Densities were evaluated on a $150 \times 150$ grid ($D^2$ from 0 to 1, $S_\Sigma$ from 0.1 to 1.2), and ratios were not shown where the combined density was below 5% of its maximum. The gray contours mark 5%, 20% and 50% of the maximum point density of the same window pairs, estimated as a two-dimensional histogram with $0.01 \times 0.01$ cells (grid points and spans weighted equally) and smoothed with a Gaussian kernel of one cell, reflected at $D^2 = 0$.

The region enclosed by the innermost gray contour (50% of the maximum) contained 27% of the grid points and 27% of the spans. Within it, dynamic discontinuities occurred at 3.3% of grid points (4.2% overall) and 8.4% of spans contained a sequence (9.5% overall). The contours mark relative density levels and the shaded regions are descriptive density ratios, not significance boundaries.

## Robustness to evidence strength

At each of the 528 settings of the observer (*Materials and Methods*), sudden dynamic change was positively associated with $D^2$ (odds ratios 1.12–1.21) and sequence occurrence was negatively associated with $S_\Sigma$ (odds ratios 0.62–0.86), with 95% CIs excluding 1. In the dynamics model, the 95% CI for $S_\Sigma$ included 1 at 508 of the 528 settings and lay above 1 at the remaining 20 (odds ratios 0.97–1.06). In the sequence model, the 95% CI for $D^2$ included 1 at 214 of the 528 settings and lay above 1 at the remaining 314 (odds ratios 0.99–1.11). $D^2$ and $S_\Sigma$ were restandardized at each setting. The 528 settings form a parameter-sensitivity analysis rather than independent replications, and the intervals are unadjusted.

## Movement fixed effects

Both joint models were refitted with movement intercepts in place of subcorpus fixed effects (Table S4). Movements without variation in the outcome do not identify within-movement slopes and were excluded: 48 movements without a sudden dynamic change (198,115 grid points in 531 movements retained) and 532 movements without a sequence passage (53,400 spans in 365 movements retained). The predictors kept the standardization of the full samples. Unpenalized logistic regressions with movement dummies were fitted by Newton–Raphson (converged in 11 and 8 iterations), with a movement-clustered sandwich covariance including the factor $G/(G - 1)$, and the estimates agreed with statsmodels fits of the same models. All covariates of the dynamics model varied within movements. For comparison, the subcorpus fixed-effects models were refitted on the same restricted samples. In the sequence analysis, the small positive association of $D^2$ was already present in the restricted sample with subcorpus fixed effects, before movement intercepts were introduced. This analysis was not part of the hypothesis family.

# Supplementary Tables

**Table S1.** Increases versus decreases with four-bar ($B = 4$) and two-bar ($B = 2$) windows. Odds ratios per SD of $D^2$ from a multinomial logit model (no event, increase, decrease; 203,794 and 210,316 grid points, excluding grid points with both an increase and a decrease and two subcorpora without an increase or a decrease). Odds ratios per SD of $D^2$ among local maxima from separate binomial logistic models of increases and decreases (37,074 and 44,540 local maxima at $B = 4$ and $B = 2$, respectively, with the $B = 4$ results illustrated in Fig. 2*A*). The ratio compares the increase and decrease odds ratios of the multinomial model. Adjusted $P$ values are Holm-adjusted across the twenty-one tests of the hypothesis family (Table S6), and 95% intervals are unadjusted.

| Term | $B = 4$ | $B = 2$ |
| --- | --- | --- |
| Multinomial model: increase | 1.20 (1.16–1.24) | 1.27 (1.22–1.31) |
| Multinomial model: decrease | 1.17 (1.13–1.21) | 1.18 (1.14–1.22) |
| Among local maxima: increase | 1.20 (1.14–1.26), $P < 0.001$, adjusted $P < 0.001$ | 1.26 (1.20–1.32), $P < 0.001$, adjusted $P < 0.001$ |
| Among local maxima: decrease | 1.19 (1.13–1.26), $P < 0.001$, adjusted $P < 0.001$ | 1.13 (1.07–1.19), $P < 0.001$, adjusted $P < 0.001$ |
| Ratio, increase / decrease | 1.03 (0.99–1.07), $P = 0.15$, adjusted $P = 0.30$ | 1.08 (1.03–1.12), $P < 0.001$, adjusted $P = 0.003$ |

**Table S2.** Comparison of window lengths $B$ for sudden dynamic changes (any direction). Rate ratios of sudden dynamic changes at local maxima relative to non-peak grid points at the same position in the bar (95% intervals from movement-level bootstrap resampling). Odds ratios per SD of $D^2$ and for the local-maximum indicator from the model with $D^2$ and the local-maximum indicator (M2), and odds ratios per SD of $D^2$ and $S_\Sigma$ from the joint model, at each window length ($B = 2$: 210,617 grid points, 580 movements; $B = 4$: 204,073, 579). At $B = 4$, the observed rate at local maxima was 6.1%, compared with a mean matched non-peak rate of 4.8%.

| $B$ | Rate ratio, local maxima | M2, $D^2$ | M2, local maximum | Joint model, $D^2$ | Joint model, $S_\Sigma$ |
|---|---|---|---|---|---|
| 2 | 1.33 (1.26–1.41) | 1.19 (1.16–1.23) | 1.27 (1.19–1.36) | 1.21 (1.18–1.25) | 1.06 (1.01–1.11) |
| 4 | 1.29 (1.23–1.35) | 1.17 (1.14–1.20) | 1.28 (1.21–1.36) | 1.18 (1.14–1.21) | 1.05 (0.99–1.10) |

**Table S3.** Sudden dynamic changes at annotated key changes. Odds ratios of near and remote key changes relative to positions without a key change, from logistic models with indicators for the start of a section and the downbeat and subcorpus fixed effects (744 near and 1,044 remote key changes, 147,955 positions without a key change, 577 movements). The last row is the model of any sudden change with standardized $D^2$ and $S_\Sigma$ added, whose odds ratios were 1.16 (1.12–1.21) and 1.06 (1.00–1.13), respectively. 95% intervals are unadjusted. The six odds ratios of the first three rows and the odds ratios of $D^2$ and $S_\Sigma$ in the last model belong to the hypothesis family (Table S6), with Holm-adjusted $P$ values $< 0.001$ except for $S_\Sigma$ (0.25). The two odds ratios of key changes in the last row are not part of the family (unadjusted $P < 0.001$ for both).

| Model | Near key change | Remote key change |
| --- | --- | --- |
| Any sudden change | 2.98 (2.41–3.69) | 4.02 (3.30–4.89) |
| Increase | 2.97 (2.30–3.85) | 3.84 (3.00–4.90) |
| Decrease | 2.22 (1.68–2.93) | 2.94 (2.29–3.77) |
| Any sudden change, with $D^2$ and $S_\Sigma$ | 2.37 (1.90–2.95) | 2.95 (2.38–3.64) |

**Table S4.** Joint models with movement fixed effects. Odds ratios per SD (95% intervals, movement-clustered) in the full sample with subcorpus fixed effects (as in Results), in the restricted sample of movements with variation in the outcome with subcorpus fixed effects, and in the same restricted sample with movement fixed effects. Dynamics: 204,073 grid points in 579 movements (full) and 198,115 grid points in 531 movements (restricted), with section start and downbeat as covariates. Sequences: 84,343 spans in 897 movements (full) and 53,400 spans in 365 movements (restricted). Intervals are unadjusted, and this analysis is not part of the hypothesis family.

| Model and predictor | Full sample, subcorpus FE | Restricted sample, subcorpus FE | Restricted sample, movement FE |
| --- | --- | --- | --- |
| Dynamics, $D^2$ | 1.18 (1.14–1.21) | 1.18 (1.15–1.22) | 1.18 (1.15–1.21), $P < 0.001$ |
| Dynamics, $S_\Sigma$ | 1.05 (0.99–1.10) | 1.05 (1.00–1.11) | 1.00 (0.96–1.05), $P = 0.91$ |
| Sequences, $S_\Sigma$ | 0.67 (0.62–0.73) | 0.73 (0.68–0.79) | 0.65 (0.59–0.71), $P < 0.001$ |
| Sequences, $D^2$ | 1.04 (0.98–1.11) | 1.08 (1.01–1.14) | 1.09 (1.02–1.16), $P = 0.013$ |

**Table S5.** The 24 subcorpora of the Distant Listening Corpus (version 3.2) analyzed in this study, ordered by the composer’s year of birth. Numbers are movements in the dynamics analysis (movements with explicit dynamic markings) and in the sequence analysis (movements with at least one valid eight-bar span). The two analyses together comprise 898 movements.

| Subcorpus | Composer | Works | Dynamics | Sequences |
| --- | --- | --- | --- | --- |
| corelli | Arcangelo Corelli | Trio sonatas, Opp. 1, 3 and 4 | 1 | 143 |
| bach_solo | Johann Sebastian Bach | Sonatas and partitas for solo violin, suites for solo cello, partita for solo flute (BWV 1001–1013) | 5 | 68 |
| scarlatti_sonatas | Domenico Scarlatti | Keyboard sonatas | 1 | 69 |
| pergolesi_stabat_mater | Giovanni Battista Pergolesi | Stabat Mater | 7 | 7 |
| wf_bach_sonatas | Wilhelm Friedemann Bach | Keyboard sonatas | 9 | 9 |
| cpe_bach_keyboard | Carl Philipp Emanuel Bach | Keyboard works | 59 | 64 |
| jc_bach_sonatas | Johann Christian Bach | Keyboard sonatas | 13 | 29 |
| kozeluh_sonatas | Leopold Koželuch | Keyboard sonatas | 39 | 49 |
| mozart_piano_sonatas | Wolfgang Amadeus Mozart | Piano sonatas | 49 | 54 |
| pleyel_quartets | Ignaz Pleyel | String quartets | 6 | 6 |
| beethoven_piano_sonatas | Ludwig van Beethoven | Piano sonatas | 63 | 64 |
| ABC | Ludwig van Beethoven | String quartets | 67 | 70 |
| schubert_winterreise | Franz Schubert | Winterreise, D. 911 | 24 | 24 |
| mendelssohn_quartets | Felix | String quartets | 23 | 24 |
| | Mendelssohn | | | |
| chopin_mazurkas | Frédéric Chopin | Mazurkas | 53 | 55 |
| schumann_liederkreis | Robert Schumann | Liederkreis, Op. 39 | 12 | 12 |
| wagner_overtures | Richard Wagner | Preludes to Tristan und Isolde and Die Meistersinger von Nürnberg | 2 | 2 |
| c_schumann_lieder | Clara Schumann | Lieder | 12 | 12 |
| tchaikovsky_seasons | Pyotr Ilyich Tchaikovsky | The Seasons, Op. 37a | 12 | 12 |
| dvorak_silhouettes | Antonín Dvořák | Silhouettes, Op. 8 | 12 | 12 |
| grieg_lyric_pieces | Edvard Grieg | Lyric Pieces | 66 | 66 |
| mahler_kindertotenlieder | Gustav Mahler | Kindertotenlieder | 5 | 5 |
| rachmaninoff_piano | Sergei Rachmaninoff | Variations on a Theme of Corelli, Op. 42 | 22 | 22 |
| medtner_tales | Nikolai Medtner | Tales | 19 | 19 |
| **Total** | | | **581** | **897** |

**Table S6.** The twenty-one tests of the hypothesis family (*Materials and Methods*). Estimates are rate or odds ratios (per SD for $D^2$ and $S_\Sigma$). *P* values are from movement-clustered Wald tests, except for the rate ratio, whose *P* value was derived from its bootstrap interval under a normal approximation on the log scale. Adjusted *P* values are Holm-adjusted across the twenty-one tests, computed from full-precision raw *P* values. *B* is the window length in bars.

| Test | Model and outcome | *B* | Estimate | *P* | Adjusted *P* |
|---|---|---|---|---|---|
| Rate ratio at local maxima | Local maxima vs. matched non-peak positions | 4 | 1.29 | $2.0 \times 10^{-23}$ | $3.0 \times 10^{-22}$ |
| $D^2$ (M2) | Any sudden change, $D^2$ and local-maximum indicator | 4 | 1.17 | $1.3 \times 10^{-26}$ | $2.3 \times 10^{-25}$ |
| Local-maximum indicator (M2) | Any sudden change, $D^2$ and local-maximum indicator | 4 | 1.28 | $3.9 \times 10^{-16}$ | $4.3 \times 10^{-15}$ |
| $D^2$ (joint model) | Any sudden change, $D^2$ and $S_\Sigma$ | 4 | 1.18 | $3.9 \times 10^{-27}$ | $7.9 \times 10^{-26}$ |
| $S_\Sigma$ (joint model) | Any sudden change, $D^2$ and $S_\Sigma$ | 4 | 1.05 | 0.08 | 0.25 |
| Increase/decrease ratio of $D^2$ | Multinomial model | 4 | 1.03 | 0.15 | 0.30 |
| Increase/decrease ratio of $D^2$ | Multinomial model | 2 | 1.08 | $5.5 \times 10^{-4}$ | 0.003 |
| $S_\Sigma$ (joint model) | Sequence in span, $S_\Sigma$ and $D^2$ | 4 | 0.67 | $6.7 \times 10^{-24}$ | $1.1 \times 10^{-22}$ |
| $D^2$ (joint model) | Sequence in span, $S_\Sigma$ and $D^2$ | 4 | 1.04 | 0.15 | 0.30 |
| $D^2$, increases | Increase among local maxima | 4 | 1.20 | $2.7 \times 10^{-12}$ | $2.4 \times 10^{-11}$ |
| $D^2$, decreases | Decrease among local maxima | 4 | 1.19 | $5.2 \times 10^{-11}$ | $4.2 \times 10^{-10}$ |
| $D^2$, increases | Increase among local maxima | 2 | 1.26 | $2.7 \times 10^{-22}$ | $3.7 \times 10^{-21}$ |
| $D^2$, decreases | Decrease among local maxima | 2 | 1.13 | $2.3 \times 10^{-6}$ | $1.4 \times 10^{-5}$ |
| Near key change | Any sudden change, key changes | 4 | 2.98 | $7.4 \times 10^{-24}$ | $1.2 \times 10^{-22}$ |
| Remote key change | Any sudden change, key changes | 4 | 4.02 | $4.9 \times 10^{-44}$ | $1.0 \times 10^{-42}$ |
| Near key change | Increase, key changes | 4 | 2.97 | $9.0 \times 10^{-17}$ | $1.1 \times 10^{-15}$ |
| Remote key change | Increase, key changes | 4 | 3.84 | $4.9 \times 10^{-27}$ | $9.4 \times 10^{-26}$ |
| Near key change | Decrease, key changes | 4 | 2.22 | $1.9 \times 10^{-8}$ | $1.3 \times 10^{-7}$ |
| Remote key change | Decrease, key changes | 4 | 2.94 | $1.8 \times 10^{-17}$ | $2.3 \times 10^{-16}$ |
| $D^2$ | Any sudden change, key changes with $D^2$ and $S_\Sigma$ | 4 | 1.16 | $7.5 \times 10^{-14}$ | $7.5 \times 10^{-13}$ |
| $S_\Sigma$ | Any sudden change, key changes with $D^2$ and $S_\Sigma$ | 4 | 1.06 | 0.06 | 0.25 |